\documentclass[aps,prb,preprint,groupedaddress]{revtex4-2}
\usepackage{graphicx} 
\usepackage{bm} 
\usepackage{dcolumn} 
\usepackage{booktabs} 
\usepackage{xcolor} 
\usepackage{hyperref}
\usepackage{epstopdf}
\usepackage{color,soul}
\usepackage{lineno}
\usepackage{amsmath}
\usepackage{mathtools}
\usepackage[normalem]{ulem}
\begin{document}
\title{Tunable magnetotransport across competing magnetic phases in the distorted kagome antiferromagnet HoPtSn}
	
\author{Abhinav~Agarwal$^{1,\S}$}
\author{Snehashish~Chatterjee$^{1,\S}$}
\author{Andrzej~Ptok$^{2,*}$}
\author{Orest~Pavlosiuk$^{1,*}$}
\author{Piotr~Wi\'sniewski$^{1}$}
\author{Dariusz~Kaczorowski$^{1}$}
\affiliation{$^1$~Institute of Low Temperature and Structure Research, Polish Academy of Sciences, Ok\'{o}lna 2, 50-422 Wroc{\l}aw, Poland
\\
$^2$~Institute of Nuclear Physics, Polish Academy of Sciences, W. E. Radzikowskiego 152, 31-342 Krak\'{o}w, Poland
\\
$^{*}$~Corresponding authors: aptok@mmj.pl, o.pavlosiuk@intibs.pl
\\
$^\S$ These authors contributed equally to this work}

\begin{abstract}
Competing magnetic phases in frustrated systems provide a fertile ground for unusual magnetic and electronic responses owing to their sensitivity to external perturbations. The distorted kagome antiferromagnet HoPtSn is an example of such a system, exhibiting successive magnetic transitions and multiple field-induced metamagnetic states at low temperatures. Here, we combine magnetic susceptibility, heat capacity, magnetotransport, and magnetization under hydrostatic pressure measurements on single crystals to investigate the interplay between the competing magnetic phases in HoPtSn. At ambient pressure, HoPtSn undergoes two magnetic transitions at $T_{\mathrm{N1}}\approx 7.3$~K and $T_{\mathrm{N2}}\approx 2.7$~K. The lower-temperature transition is accompanied by pronounced thermal and magnetic hysteresis, indicating its first-order character. Magnetization measurements reveal a series of field-induced transitions and a strongly anisotropic low-temperature phase diagram. Correspondingly, the magnetotransport exhibits sharp anomalies across the metamagnetic transitions together with clear field-history dependence, while Hall resistivity measurements reveal additional features that emerge within the ordered state. These results point to a strong coupling between electronic transport and magnetic reconstruction. Hydrostatic pressure leaves $T_{\mathrm{N1}}$ nearly unchanged, while gradually shifts $T_{\mathrm{N2}}$ to higher temperatures, indicating that the competing magnetic phases respond differently to lattice compression, while the first-order transition remains robust throughout the investigated pressure range. Electronic structure calculations reveal several Dirac-like crossings near the Fermi level, suggesting possible interplay between these features and the complex magnetic phase space. Taken together, our results show that HoPtSn hosts a delicate balance between competing magnetic states, whose reconstruction leaves distinct signatures in the transport properties and can be continuously tuned by pressure. These findings highlight distorted kagome antiferromagnets as a promising platform for exploring the interplay between magnetic phase competition and electronic transport.
\end{abstract}
\maketitle

\section{Introduction}
The ternary compounds $RTX$ ($R$ = rare earth, $T$ = transition metal, and $X$ = main group element) crystallize in several closely related structure types, including hexagonal ZrNiAl and Fe$_2$P structures (space group $P\bar{6}2m$), and exhibit a wide variety of magnetic ground states depending on their composition and crystal structure~\cite{pottgen,ehlers,tbnisn,rnisn,hofesi,dypdin,morosan,lin,chadov,sawai}. In many of these systems, the interplay between magnetic anisotropy and competing exchange interactions gives rise to multiple ordered states and complex magnetic phase diagrams.

Distorted kagome compounds belonging to this family have attracted growing interest because reduced symmetry and inequivalent exchange pathways provide a natural setting for frustration and competing interactions. In
metallic rare-earth-based systems, the magnetic interactions are not restricted to nearest neighbours but can include next nearest neighbour and interlayer Ruderman--Kittel--Kasuya--Yosida (RKKY) exchange, together with crystal-field anisotropy and dipolar coupling. When competing interactions are close in energy, no single magnetic configuration may be strongly preferred, and the system may develop partial order, spin-ice states, noncollinear or spiral structures, or a sequence of field-induced phases~\cite{Huang2023}. Interestingly, in some $f$-electron compounds, geometrical frustration also competes with Kondo screening and may suppress conventional long-range order, providing a route toward non-Fermi-liquid behavior and quantum criticality~\cite{Ishant2025,Budko2004}. Therefore, the resulting ground state depends not only on the geometry of the distorted kagome lattice but also on the chemical identity of the magnetic ion and the surrounding transition-metal and main-group framework. Within this family, HoAgGe and HoPtSn provide an instructive comparison because both contain distorted kagome networks of Ho ions but exhibit markedly different magnetic ground states. HoAgGe has easy axes in the $ab$ basal plane and realizes a kagome-spin-ice state with fractional magnetization plateaus~\cite{hoaggescience}. HoPtSn, in contrast, has the $c$-axis as the easy magnetization direction and undergoes successive transitions from a collinear antiferromagnetic state to a spiral ground state~\cite{hoptsnneutron,hoptsnprm}. This contrast shows that the distorted kagome arrangement of Ho atoms alone does not determine the magnetic behavior. The different interlayer and intralayer Ho-Ho distances, together with the distinct Ag-Ge and Pt-Sn frameworks, can lead to different local crystal-field environments and electronic structures, as well as different indirect exchange pathways, thereby resulting in different balances among the relevant magnetic energy scales.

Recent single-crystal studies established two successive antiferromagnetic transitions in HoPtSn at $T_\mathrm{N1}=7.3$~K and $T_\mathrm{N2}=2.7$~K, with the lower-temperature transition being of first order~\cite{hoptsnprm}. These observations are consistent with neutron diffraction measurements, which revealed a collinear antiferromagnetic phase below $T_{\mathrm N1}$ and a spiral antiferromagnetic ground state below $T_{\mathrm N2}$~\cite{hoptsnneutron}. Furthermore, several field-induced transitions have been observed for magnetic field applied along the $c$ axis, indicating a rich low-temperature magnetic phase diagram. Interestingly, the magnetic behavior of HoPtSn bears similarities to several frustrated magnets hosting successive magnetic transitions, where a collinear antiferromagnetic state gives way to a lower-temperature noncollinear or spiral phase~\cite{Qureshi2026}. In such systems, small changes in exchange interactions can substantially modify the relative stability of competing phases, making external parameters such as magnetic field and pressure particularly useful for probing the underlying energy landscape.

Although the magnetic structures and phase diagram of HoPtSn have been reported previously, much less is known about how the competing magnetic states influence the electronic transport properties. In particular, the effect of the field-induced magnetic reconstruction and the first-order transition on the transport properties has not been investigated in detail. Furthermore, the response of these competing phases to external pressure remains largely unexplored. Because hydrostatic pressure provides a clean way of modifying interatomic distances without introducing chemical disorder, it offers an effective means of probing the stability of the magnetic phases and their sensitivity to changes in the exchange interactions.

In this work, we combine heat capacity, magnetotransport, and magnetization under hydrostatic pressure measurements on single-crystalline HoPtSn together with electronic structure calculations. We show that the low-temperature magnetic phase diagram of HoPtSn is governed by competing magnetic phases whose reconstruction leaves distinct signatures in the transport properties. The measurements under pressure further reveal that these phases respond differently to lattice compression. Taken together, our results highlight HoPtSn as a distorted kagome antiferromagnet in which magnetic phase competition can be tracked through both transport and thermodynamic probes.

\section{Methods}

\subsection{Synthesis of single crystals}

Single crystals of HoPtSn were grown by self-flux method with a Ho:Pt:Sn ratio of $1$:$1$:$15$. High-purity elements were placed in an alumina crucible, sealed in an evacuated quartz tube, heated to $1050^{\circ}$C and held for $30$~h, then cooled to $800^{\circ}$C within $50$~h. The melt was subsequently cooled to $400^{\circ}$C at a rate of $2^{\circ}$C/h, where the excess Sn flux was removed using centrifugation~\cite{hoptsnprm}. 
The grown crystals are rod-shaped, with their long axis being parallel to the crystallographic $c$ direction [Fig.~S1(d) in the Supplementary Information (SI)].

\subsection{Characterization}

Scanning electron microscopy (SEM) and energy-dispersive x-ray spectroscopy (EDX) were performed using a FEI scanning electron microscope equipped with an EDAX Genesis XM4 spectrometer. 
The analysis confirmed chemical homogeneity and stoichiometry close to the nominal $1$:$1$:$1$ composition [Fig.~S1(c) in the SI]. 
The obtained single crystals were characterized by x-ray diffraction employing an Oxford Diffraction Xcalibur four-circle diffractometer equipped with a CCD camera and using Mo-K$\alpha$ radiation. 
Laue backscattering diffraction was performed using a Proto Laue-COS to determine crystal orientation and verify crystal quality [Laue diffraction pattern is shown in Fig.~S1(b) in the SI].

Magnetic susceptibility and magnetization measurements were carried out in the temperature range $2$--$300$~K in magnetic fields up to $7$~T using a Quantum Design SQUID magnetometer (MPMS-XL). 
Pressure-dependent magnetization was measured in the temperature interval $1.8$--$9$~K in magnetic fields up to $1$~T under hydrostatic pressure up to 1.23 GPa using a BeCu piston-type pressure cell (CamCool Research Ltd.) with Daphne oil as a pressure medium. A tiny piece of Sn served as manometer, with pressure estimated from the pressure dependence of its superconducting transition temperature~\cite{camcool}. The experiments were carried out in the same MPMS-XL magnetometer. 
Heat capacity was measured from $2$ to $14$~K in magnetic fields up to $0.8$~T applied along the $c$ axis using a relaxation method implemented in a Quantum Design PPMS-9 platform. The field-dependent heat capacity measurements were performed point by point at constant temperature and stable magnetic field, with each point recorded three times. 
For the electrical transport measurements, rod-shaped single crystals were cut and polished. The experiments were carried out in the temperature range $1.9-300$~K and magnetic fields up to $9$~T using the PPMS-9 platform and standard four-probe ac technique. Electrical contacts were made by attaching silver wires to the sample with silver epoxy paste. 

\begin{figure}
	\centering
	\includegraphics[width=0.5\linewidth]{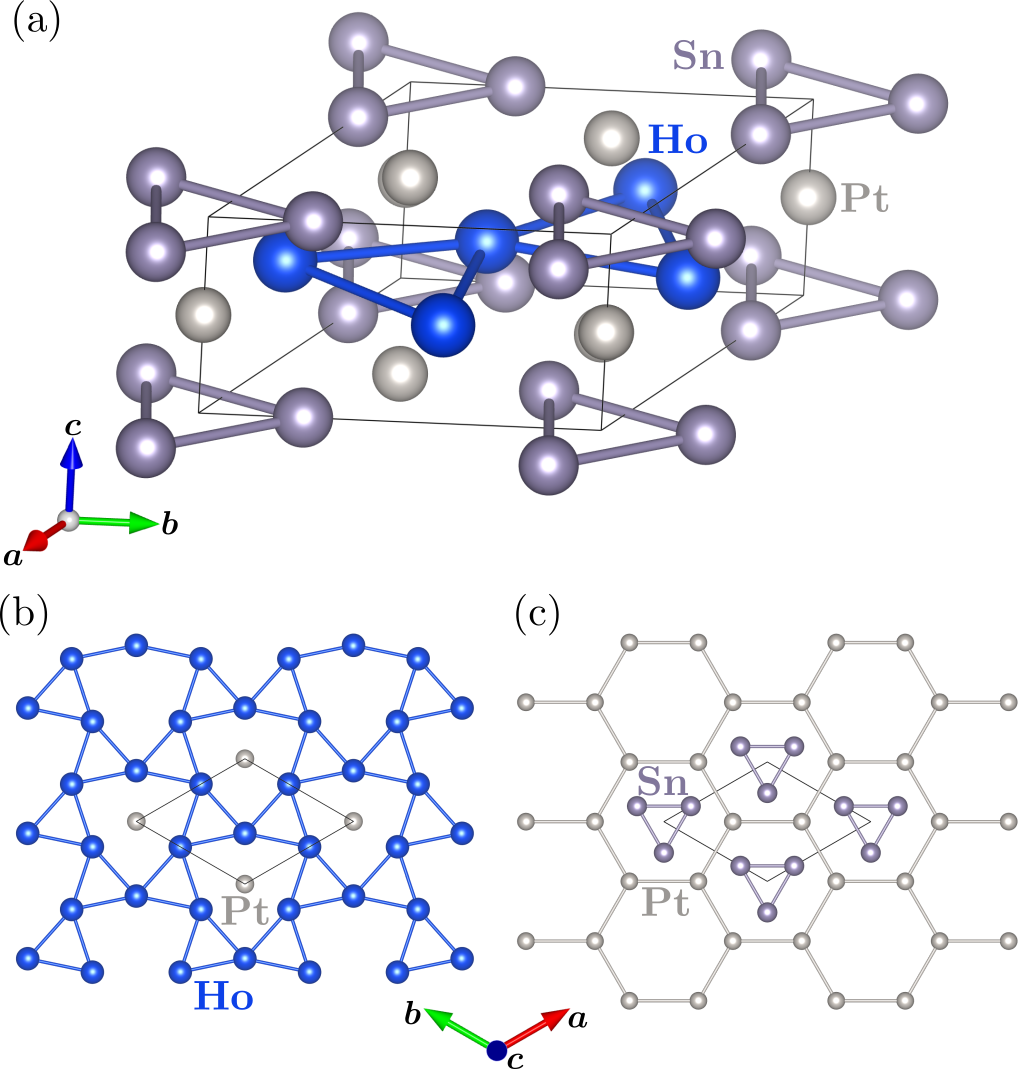}
	\caption{(a) HoPtSn crystal structure with $P\bar{6}2m$ symmetry. 
    Top of views of Ho-Pt (b) and Sn-Pt (c) planes. 
    Ho-Pt layer contains a distorted kagome lattice of Ho atoms decorated by Pt atoms, while Sn-Pt layer realizes triangular motifs formed by Sn atoms and a honeycomb lattice of Pt atoms.}
	\label{crystal}
\end{figure}

\subsection{Computational details}

The first-principles density functional theory (DFT) calculations were performed using the projector augmented-wave (PAW) potentials~\cite{blochl.94} implemented in 
Vienna {\it Ab initio} Simulation Package ({\sc VASP})~\cite{kresse.hafner.94,kresse.furthmuller.96,kresse.joubert.99}.
For the exchange-correlation energy, the generalized gradient approximation (GGA) in the Perdew--Burke--Ernzerhof (PBE) parametrization was used~\cite{perdew.burke.96}.
The optimization of the lattice parameters in the presence of the spin-orbit coupling (SOC) was performed in conventional unit cell.
In this case, the Ho $4f$ electrons were treated as a core states, while the energy cutoff for the plane-wave expansion was set to $350$~eV.
As a convergence criterion of the optimization loop, we took the energy change below $10^{-6}$~eV and $10^{-8}$~eV for ionic and electronic degrees of freedom, respectively.
The non-magnetic structure was optimized with $6 \times 6 \times 13$ $\textbf{k}$-grids generated using the Monkhorst--Pack scheme~\cite{monkhorst.pack.76}.
The symmetry of the system was analyzed with {\sc FindSym}~\cite{stokes.hatch.05} and {\sc Spglib}~\cite{togo.tanaka.18}, while momentum space analysis was performed within {\sc SeeK-path}~\cite{hinuma.pizzi.17}.

In the case of the magnetic phase, the Ho $4f$ states were treated as valence states.
The energy cutoff for the plane-wave expansion was increased to $600$~eV.
Additionally, the correlation effects for $f$ states were included using the simplified (rotationally invariant) DFT+U approach introduced by Dudarev {\it et al.}~\cite{dudarev.botton.98}.
We assumed the effective on-site Coulomb interactions of $U = 6$~eV.


\section{Results and discussion}

\begin{figure*}[!ht]
	\centering
	\includegraphics[width=0.9\linewidth]{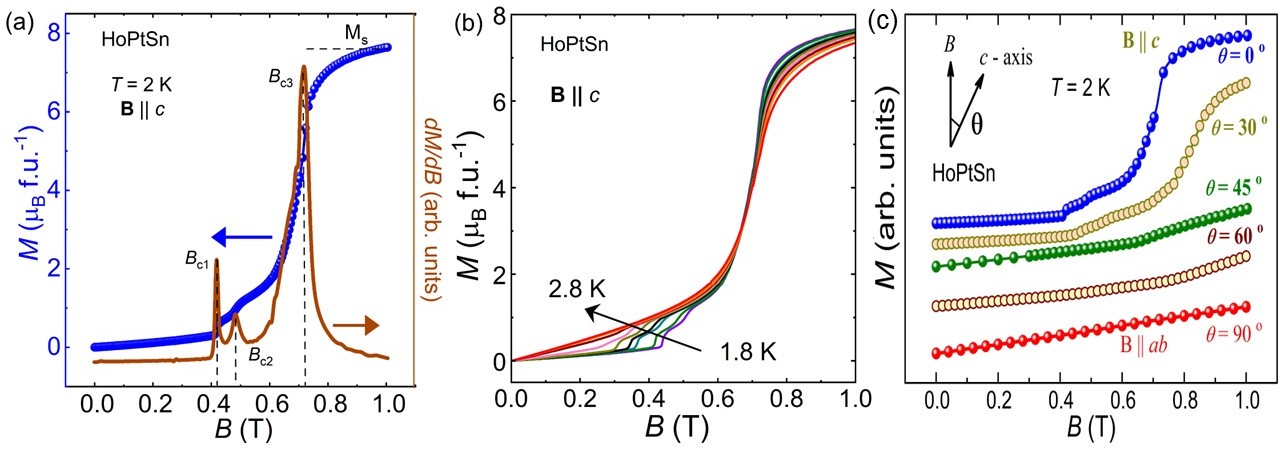}
	\caption{(a) Magnetic field dependence of magnetization (left axis) and its derivative over magnetic field (right axis) for HoPtSn obtained at $T=2$~K with magnetic field applied parallel to $c$ axis. Vertical dashed lines mark the critical magnetic fields of the metamagnetic transitions. Horizontal dashed line indicates the saturation magnetization. (b) Magnetic field dependence of magnetization measured at several constant temperatures in the range $1.8$--$2.8$~K for magnetic field applied along $c$ axis. (c) Magnetization curves for HoPtSn at $T=2$~K measured for different orientations of the applied magnetic field. For clarity, the curves are vertically shifted with respect to each other.}
	\label{mh}
\end{figure*}

\subsection{Crystal structure}

X-ray diffraction analysis confirmed that HoPtSn crystallizes in the hexagonal non-centrosymmetric structure with $P\bar{6}2m$ symmetry (space group No.~189). The obtained lattice parameters, $a = 7.420$~\AA\ and $c = 3.976$~\AA, are consistent with previous reports~\cite{hoptsnprm}.
The crystal structure of HoPtSn is shown in Fig.~\ref{crystal}(a). Ho-Pt and Sn-Pt layers are stacked alternatively along the $c$-axis. 
The Ho atoms occupy the Wyckoff position $3g$ ($0.5947$,~$0$,~$0.5$), while the Sn atoms are at the $3f$ site ($0.2591$,~$0$,~$0$).
Pt atoms occupy two crystallographic nonequivalent sites: Pt1 at Wyckoff position $2c$ ($1/3$,~$2/3$,~$0$) and Pt2 at Wyckoff position $1b$ ($0$,~$0$,~$1/2$). 

The nearest-neighbor Ho-Ho distance within the plane ($3.95$~\AA) is smaller than the interlayer separation ($3.976$~\AA). In the $ab$-plane, Ho-atoms form a  kagome net distorted by opposite rotations of the two types of triangles by an angle of approximately $13.53^{\circ}$ and Pt1 atoms sit at the center of the distorted hexagon as shown in the Fig.~\ref{crystal}(b) and Fig.S1(a) in the SI. Interestingly, Pt2 atoms form a honeycomb lattice while Sn atoms form triangles [see Fig.~\ref{crystal}(c)]. 
The distorted Ho network preserves the kagome connectivity but creates several inequivalent Ho–Ho exchange	paths. At the same time, the Pt–Sn framework provides a path to the conduction electrons and can influence the indirect exchange between the Ho moments. The balance between these interactions, together with the strong crystal-field anisotropy of Ho$^{3+}$, is consistent with the successive collinear and spiral antiferromagnetic phases observed in HoPtSn~\cite{hoptsnprm}.
As will be shown in the following, HoPtSn indeed exhibits successive magnetic transitions, field-induced metamagnetic phases, and a first-order transition at low temperatures, pointing to a delicate balance between competing magnetic configurations.


\subsection {Magnetic properties and thermodynamic signatures of competing phases}
The magnetic susceptibility and heat capacity data, shown in Figs.~S2 and S4 in the SI, are consistent with the recent single-crystal study by Liu \textit{et al.}~\cite{hoptsnprm}. Two successive antiferromagnetic transitions are observed at $T_\mathrm{N1}$ = 7.3 K and $T_\mathrm{N2}$ =2.7 K. While the anomaly at $T_\mathrm{N1}$ appears relatively conventional, the lower transition is accompanied by pronounced thermal hysteresis in both magnetization and heat capacity, indicating its first-order character. The magnetization data further identify the $c$-axis as the easy magnetization direction.

Above 100 K, the magnetic susceptibility, $\chi(T)$, follows the Curie-Weiss (CW) law for both $\mathbf{B}\parallel c$ and $\mathbf{B}\parallel ab$ [Figs.~S2(c) and S2(d) in the SI], producing effective moments close to those expected for Ho$^{3+}$ ions. Small deviations from linearity of $\chi^{-1}(T)$ at lower temperatures are likely associated with crystalline electric field (CEF) effects. The fitted Curie-Weiss temperatures have opposite signs for the two field orientations (see Table~\ref{tab:CW}), indicating that the magnetic interactions are highly direction dependent. The large difference between the two values, $\Delta\theta_p=29$ K, reflects a sizable uniaxial anisotropy and is comparable to that reported for the isostructural compound CePdIn~\cite{updin}.

Additional insight into the field evolution of the magnetic phases is provided by the temperature dependence of the magnetization measured under different magnetic fields applied along the easy $c$ axis, shown in Fig.~S3 in the SI. At low fields, two anomalies associated with $T_{\mathrm N1}$ and $T_{\mathrm N2}$ can be clearly identified. With increasing field, the anomalies at $T_{\mathrm N1}$ and $T_{\mathrm N2}$ are gradually suppressed and become less distinct.
Above approximately 0.5~T, the anomaly corresponding to $T_{\mathrm N2}$ vanished, while the second-order transition at $T_{\mathrm N1}$ became significantly weaker around 0.7~T, indicating that the applied magnetic field progressively destabilizes the ordered states and drives the system toward a spin-polarized state. A $B$--$T$ phase diagram depicted in Fig.~S5(a) in the SI clearly shows the evolution of low-temperature spiral antiferromagnetic state (SAFM) and high-temperature antiferromagnetic state (AFM) with magnetic field. These results are consistent with the metamagnetic behavior observed in the isothermal magnetization measurements and further highlight the strong sensitivity of the low-temperature phases to magnetic field.

\begin{table}[h]    
    \caption{N\'{e}el temperatures, $T_\mathrm{N}$; effective magnetic moments, $\mu_{eff}$; and paramagnetic Curie temperatures, $\theta_p$, for $\textbf{B}\parallel c$ and $\textbf{B}\parallel ab$ measurement configurations.}
    \begin{tabular}{p{0.1\textwidth}p{0.1\textwidth}p{0.1\textwidth}p{0.1\textwidth}p{0.05\textwidth}}
        \hline
        config. &  $T_\mathrm{N1}$ & $T_\mathrm{N2}$  & $\mu_{eff}$   & $\theta_P$   \\
         & (K) & (K) & ($\mu_B$) & (K) \\
        \hline 
        $\textbf{B}\parallel c$ & $7.3$ & $2.7$ & $10.0$ & $18.25$ \\ 
        $\textbf{B}\parallel ab$ & $7.3$ & $2.7$ & $10.96$ & $-10.75$  \\ 
        \hline
    \end{tabular}
    \label{tab:CW}
\end{table}

The strong anisotropy is also reflected in the field dependence of the magnetization. For the magnetic field applied along the $c$-axis, a sequence of field-induced transitions is observed below $T_\mathrm{N2}$, whereas the response for $\mathbf{B}\parallel ab$ is much smoother [Figs.~S2(e) and~S2(f) in the SI]. 
A closer inspection of the field dependence of the magnetization for $\mathbf{B}\parallel c$ reveals a series of metamagnetic anomalies [Fig.~\ref{mh}(a)]. At 2~K, at least three distinct transitions are observed at $B_\mathrm{C1}=0.39$ T, $B_\mathrm{C2}=0.45$ T, and $B_\mathrm{C3}=0.74$ T, determined from the peaks in $dM/dB$ [Fig.~\ref{mh}(a)].
The anomaly at $B_\mathrm{C3}$ is accompanied by an abrupt increase in magnetization and is followed by saturation above 1 T, consistent with a transition to a spin-polarized state. The saturation magnetization is around 8~$\mathrm{\mu_B}$ which is smaller than the free ion value 10~$\mathrm{\mu_B}$ of $\mathrm{Ho^{3+}}$. With increasing temperature, the lower-field anomalies gradually weaken and disappear above $T_\mathrm{N2}$, indicating that they are intimately connected to the low-temperature phase below $T_{\mathrm N2}$ [Fig.~\ref{mh}(b)]. Measurements performed with the field tilted from the $c$ axis by several different angles reveal intermediate behavior, indicating that the field component along the easy axis is crucial in stabilizing the field-induced phases [Fig.~\ref{mh}(c)].

\begin{figure}[!b]
	\centering
	\includegraphics[width=0.5\linewidth]{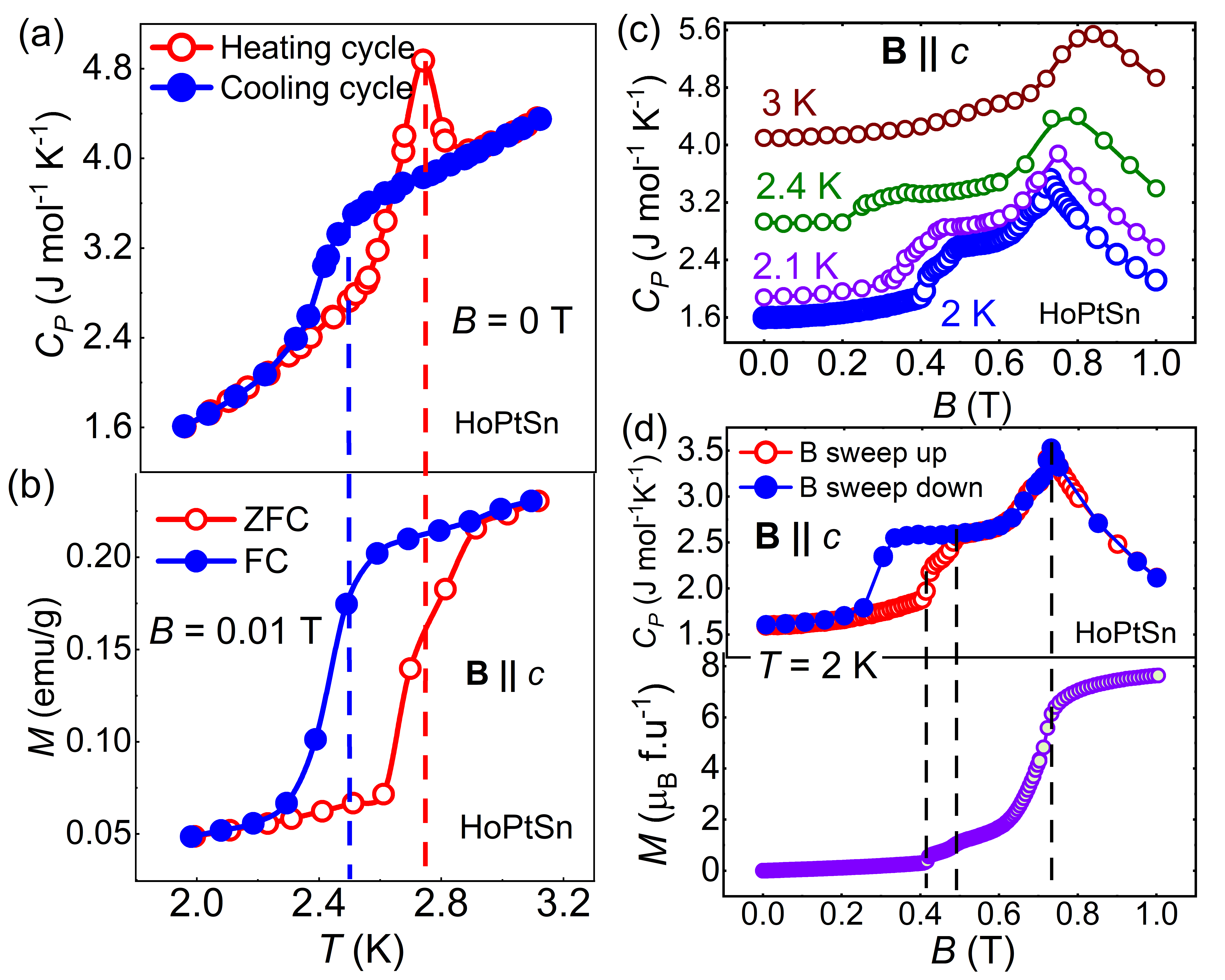}
	\caption{(a) Temperature dependence of specific heat measured during heating and cooling cycles in zero magnetic field. (b) Temperature dependence of magnetization measured under FC and ZFC protocols in $B=0.01$~T applied along $c$ axis. Dashed red and blue lines mark the magnetic transition temperature in the heating and cooling mode, respectively. (c) Specific heat as a function of magnetic field applied along $c$ axis at several temperatures. (d) Upper panel: magnetic field dependence of specific heat measured upon increasing and decreasing field applied parallel to $c$ axis at $T=2$~K. Lower panel: magnetization as a function of magnetic field applied parallel to $c$ axis at $T=2$~K. Black dashed lines point to the critical magnetic fields of the metamagnetic transitions.}
	\label{Cp}
\end{figure}

To further probe the first-order nature of the transition at $T_{\mathrm N2}$, a detailed heat capacity measurements were performed. As shown in Fig.~\ref{Cp}(a), the temperature dependence of $C_p$ measured during cooling and heating cycle exhibits a clear hysteresis of approximately 0.3 K. Similar behavior is observed in magnetization measured under field-cooled and zero-field-cooled conditions [Fig.~\ref{Cp}(b)], confirming the first-order nature of that transition.

The evolution of the low-temperature phases under the magnetic field is also reflected in the field dependence of the heat capacity. At $T=2$ K, $C_p(B)$ initially increases with field and reaches a maximum near 0.7 T, where its value exceeds twice the value in the zero-field. At higher fields, the heat capacity decreases rapidly as the system approaches the spin-polarized state. In addition, the metamagnetic anomalies observed in $M(B)$ are also visible in $C_p(B)$. Measurements performed during increasing and decreasing field sweeps reveal a clear hysteresis loop [Fig.~\ref{Cp}(d)], providing further evidence that the field-induced metamagnetic transitions are of the first order.
Overall, the magnetization and heat capacity measurements reveal that HoPtSn hosts a rich low-temperature phase diagram involving successive antiferromagnetic phases and multiple field-induced states, see Fig.~S5(d) in the SI. The pronounced thermal and magnetic hysteresis associated with the transition at $T_\mathrm{N2}$, together with the field-induced hysteresis observed at 2 K, points to a delicate balance between competing magnetic configurations. The influence of these field-induced phases on the electronic transport is discussed below.
\begin{figure*}[!ht]
	\centering
	\includegraphics[width=\linewidth]{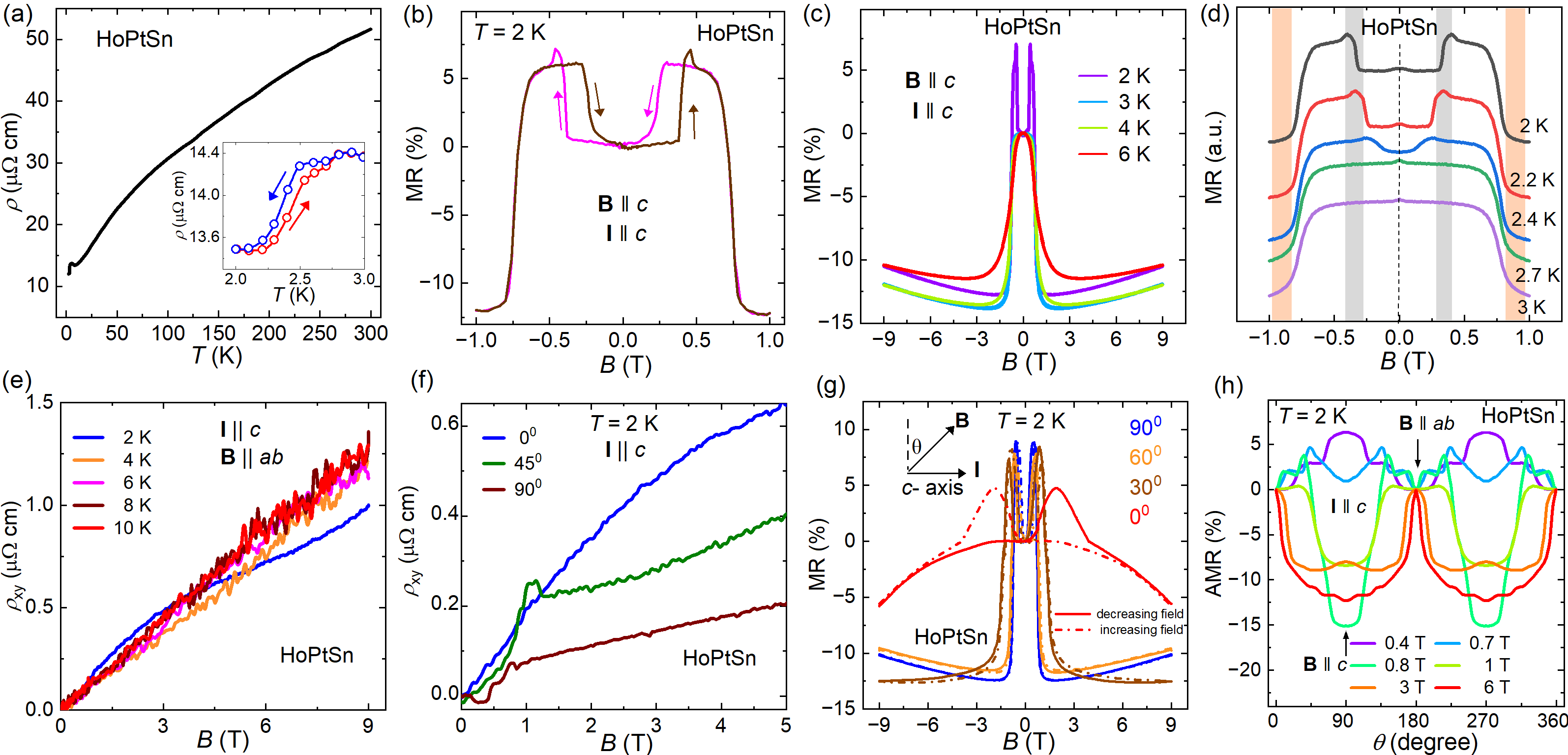}
	\caption {(a) Temperature variation of electrical resistivity. Inset shows a thermal-hysteresis at first-order transition $T_\mathrm{N2}$. (b) Magnetoresistance as a function of magnetic field applied parallel to the $c$ axis at $T=2$~K measured for both increasing and decreasing $B$. (c) Magnetoresistance as a function of magnetic field applied parallel to the $c$ axis at several temperatures. (d) Low-field MR at different temperatures from 2-3~K. (e) Hall resistivity data at various temperatures. (f) Hall resistivity versus magnetic field at $T=2$~K for different field orientations. (g) MR at $T=2$~K for different field orientations. (h) Angular dependence of magnetoresistance measured at $T=2$~K and at different magnetic fields.}
	\label{MR}
\end{figure*}
\subsection{Magnetotransport signatures of magnetic reconstruction}
Figure~\ref{MR} shows the temperature and field dependence of the electrical transport properties. The electrical resistivity shown in Fig.~\ref{MR}(a) exhibits metallic behavior over the entire temperature range, with anomalies visible near the magnetic ordering temperatures, indicating that charge transport is sensitive to the onset of magnetic order.

More pronounced effects emerge in the magnetoresistance (MR).
For a magnetic field applied along the easy $c$ axis, the MR at low temperatures exhibits a sequence of anomalies that closely follow the critical fields identified from the magnetization measurements. At 2 K, the MR increases slightly with increasing field up to $B_{\mathrm {C1}}$, then rises sharply and exhibits an anomaly at $B_{\mathrm {C2}}$, subsequently it changes sign from positive to negative and decreases rapidly near the metamagnetic transition $B_{\mathrm {C3}}$, after which MR increases continuously up to the highest values of magnetic field while remaining negative. [see Fig.~\ref{MR}(b)-(c)]. The positions of these anomalies coincide well with those observed in $M(B)$ and $C_p(B)$, demonstrating that the electronic transport is strongly affected by the field-induced magnetic reconstruction.
The complex MR$(B)$ behavior may result from a Fermi-surface reconstruction driven by field-induced reorientation of magnetic moments, as the system evolves from the AFM state to a spin-polarized phase through intermediate magnetic states. 
The temperature evolution of the MR further supports this picture [see Fig.~\ref{MR}(d)]. The anomalies (light gray area) gradually weaken with increasing temperature and disappear above $T_\mathrm{N2}$, mimicking the behavior of the low-field metamagnetic transitions. However, the anomaly related to the transition into fully polarized state (light orange area) remains observable for $T > T_{\mathrm{N2}}$. 
This close correspondence between magnetic and transport measurements indicates that low-temperature transport properties are intimately connected with the phase evolution below $T_\mathrm{N2}$.

Given the strong dependence of $M(B)$ on the direction of the applied magnetic field, we measured MR$(B)$ at different orientation of $B$ at $T=2$~K, where the anomalies are most clearly visible.  
The angular dependence of the MR provides further insight into the anisotropic character of the field-induced phases. As the magnetic field rotates away from the $c$ axis ($\theta = 90^\circ$), the metamagnetic anomalies gradually weaken and evolve into a smoother field dependence for $\mathbf{B}\parallel ab$ ($\theta = 0^\circ$). 
Interestingly, although the magnetization for $\mathbf{B}\parallel ab$ does not show pronounced hysteresis, the corresponding MR exhibits a sizeable hysteretic behavior [as shown in Fig.~\ref{MR}(g)].

This suggests that charge transport is particularly sensitive to subtle changes in the magnetic state, which is also reflected in the anisotropic magnetoresistance (AMR$=[(\rho(\theta)-\rho(\theta=0^{\circ}))/\rho(\theta=0^{\circ})]$). AMR measured at $T$ = 2~K and at several magnetic fields is shown in Fig.~\ref{MR}(h). Near the metamagnetic region, the angular dependence deviates noticeably from a simple sinusoidal form and evolves significantly with the magnetic field, indicating that the scattering processes are closely tied to the field-induced magnetic reconstruction.

The Hall resistivity remains nearly linear over a broad temperature range [see Fig.~\ref{MR}(e)]. However, at 2 K, an additional broad hump-like feature develops at higher magnetic fields. Interestingly, the shape and magnitude of this anomaly evolve significantly with field orientation [Fig.~\ref{MR}(f)], indicating that the Hall response is highly sensitive to the anisotropic low-temperature magnetic state. The appearance of this anomaly exclusively below $T_{\mathrm N2}$ and its pronounced angular dependence suggest that it originates from a field-induced reconstruction of the low-temperature magnetic state rather than from an ordinary multiband contribution. Although the microscopic origin of this behavior remains to be clarified, these results provide further evidence that the electronic transport remains strongly coupled to the underlying magnetic phase evolution.

The transport measurements clearly show that the field-induced phases in HoPtSn are accompanied by pronounced changes in the electronic response. We next investigate how hydrostatic pressure modifies the magnetic phase diagram and influences the stability of competing low-temperature phases.


\begin{figure}[!b]
	\centering
	\includegraphics[width=0.5\linewidth]{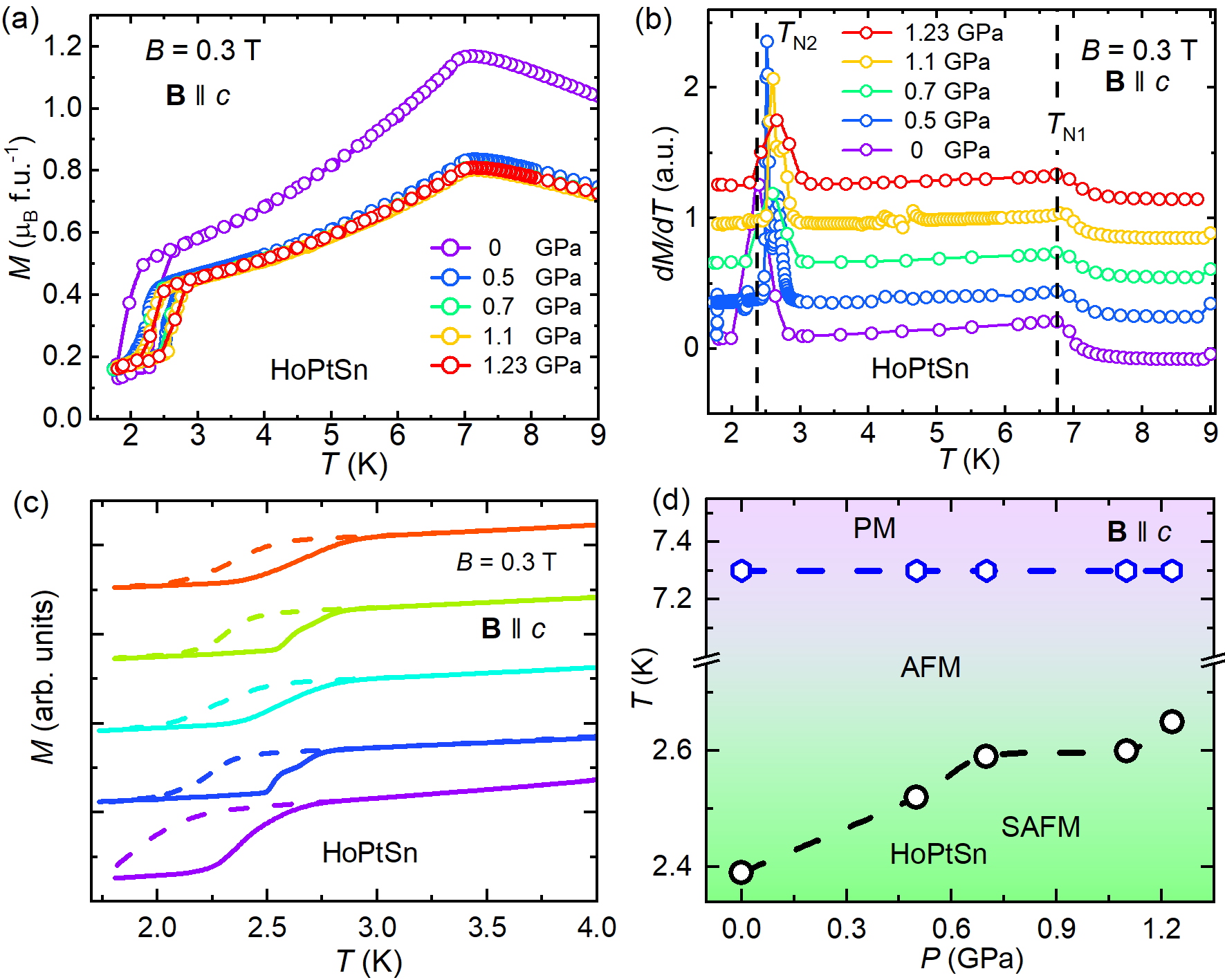}
	\caption{(a) Magnetization as a function of temperature measured at $B=0.3$~T with $\textbf{B}\parallel c$ for several pressures. (b) Derivative of the data presented in panel (a) as a function of temperature. Dashed lines mark $T_\mathrm{N1}$ and $T_\mathrm{N2}$ at ambient pressure. (c) Temperature dependence of magnetization measured under ZFC and FC protocols at $B=0.3$~T with $\textbf{B}\parallel c$ for several values of pressure (curves are shifted for clarity). (d) Pressure-temperature phase diagram of HoPtSn. SAFM, AFM and PM denote spiral antiferromagnetic, collinear antiferromagnetic and paramagnetic states, respectively.}
	\label{mtpressure}
\end{figure}

\begin{figure*}[hbt]
	\centering
	\includegraphics[width=\linewidth]{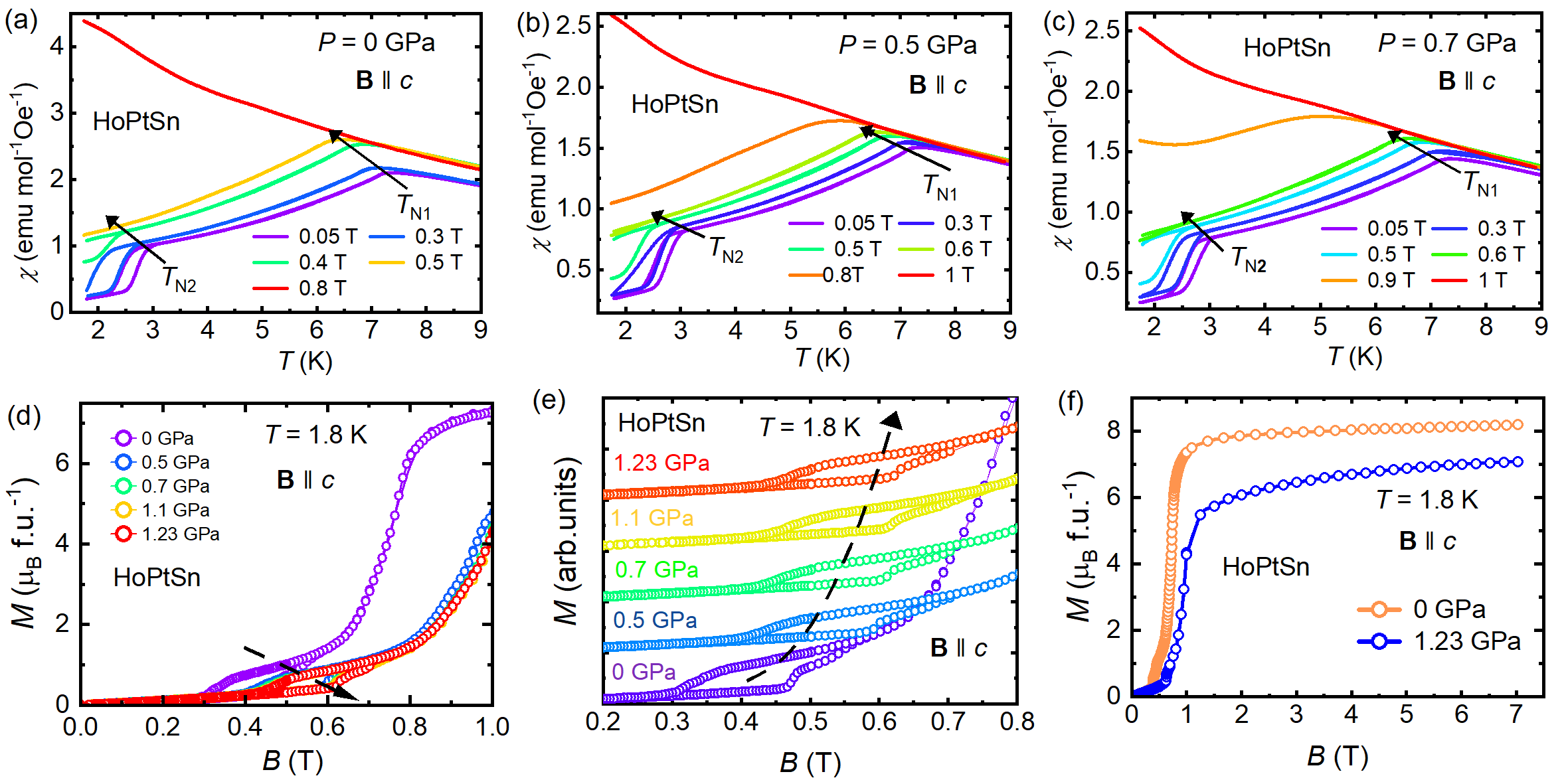}
	\caption{Temperature dependence of magnetic susceptibility measured at several magnetic fields applied parallel to $c$ axis at ambient pressure (a), $P=0.5$~GPa (b) and $P=0.7$~GPa (c). Black arrows indicate the shifts of $T_{\mathrm{N1}}$ and $T_{\mathrm{N2}}$ with increasing magnetic field. (d) Magnetic field dependence of magnetization measured at $T=1.8$~K with $\textbf{B}\parallel c$ for several pressures. Black arrow indicates the pressure-induced shift of the MMT fields. (e) Magnetic field dependence of magnetization measured with increasing and decreasing magnetic field highlighting the evolution of hysteresis loops with increasing pressure (curves are shifted for clarity). Black arrow indicates the movement of the hysteresis loop toward higher fields under applied pressure. (f) Magnetic field dependence of magnetization measured at $T=1.8$~K, at ambient pressure and at $1.23$~GPa.}
	\label{mhpressure}
\end{figure*}
\subsection{Magnetization under hydrostatic pressure}
Since pressure modifies interatomic distances and thereby tunes the exchange interactions without introducing chemical disorder, it provides a clean way to probe how the balance between the low-temperature phases evolves.

Figure~\ref{mtpressure}(a) shows the temperature dependence of the magnetization measured at $B=0.3$~T under pressures up to $1.23$~GPa. 
The evolution of the transition temperatures $T_\mathrm{N1}$ and $T_\mathrm{N2}$ was tracked using $dM/dT$ curves [Fig.~\ref{mtpressure}(b)]. 
$T_\mathrm{N1}$ remains almost pressure independent, while $T_\mathrm{N2}$ shifts slightly to higher temperatures with increasing pressure.
In addition, the thermal hysteresis associated with the lower transition persists up to the highest applied pressure  with only a small shift to the region of higher $T$ [Fig.~\ref{mtpressure}(c)], indicating that the first-order character of the transition remains robust under compression.

The resulting pressure-temperature phase diagram is presented in Fig.~\ref{mtpressure}(d). Although pressure does not introduce new phases, it modifies the relative stability of the existing magnetic states. Such behavior is often encountered in frustrated systems with multiple nearly energetically degenerate magnetic states, where relatively small perturbations can substantially modify the phase boundaries.
In particular, the low-temperature spiral phase below $T_{\mathrm N2}$ expands towards higher temperatures with increasing pressure, whereas the transition at $T_{\mathrm N1}$ remains nearly unaffected. These contrasting responses indicate that the competing phases do not evolve identically under pressure and point to a delicate balance between the low-temperature magnetic states.

The influence of pressure becomes even more apparent in the presence of magnetic field. 
Figs.~\ref{mhpressure}(a-c) display the isobaric $M(T)$ curves measured under various magnetic fields applied parallel to $c$ axis. 
At ambient pressure, increasing $B$ suppresses the AFM order: the transition at $T_\mathrm{N2}$ disappears for fields above $0.5$~T, while the transition at $T_\mathrm{N1}$ is no longer visible at $0.8$~T, beyond which the system enters a field-polarized state [Fig.~\ref{mhpressure}(a)].
At $0.5$~GPa, hysteresis persists up to $0.6$~T, and $T_\mathrm{N1}$ remains visible up to $0.8$~T, with complete suppression at $1$~T [Fig.~\ref{mhpressure} (b)]. 
At $0.7$~GPa, hysteresis is still present at $0.6$~T, and $T_\mathrm{N1}$ persists even at $0.9$~T.
These results demonstrate that while external magnetic fields suppress AFM order by driving system toward a polarized state, hydrostatic pressure counteracts this effect by enhancing the AFM transitions, as seen from the increase of $T_\mathrm{N2}$ under pressure. 

Further insight is obtained from the field dependence of the magnetization under different pressures measured at $T=1.8$ K [Fig.~\ref{mhpressure}(d)].
The magnetization was measured during both increasing and decreasing magnetic-field sweeps, allowing us to assess the presence and evolution of magnetic hysteresis under pressure.
The sequence of metamagnetic transitions observed at ambient pressure is preserved throughout the investigated pressure range, but the corresponding critical fields shift systematically towards higher values with increasing pressure. Likewise, the hysteresis associated with the first-order transition gradually moves to higher fields [Fig.~\ref{mhpressure}(e)]. 
At the highest pressure of $1.23$ GPa, the magnetization reaches about $7~\mu_B$/f.u. within the available field range, compared with approximately $8~\mu_B$/f.u. at ambient pressure [Fig.~\ref{mhpressure}(f)]. 
Thus, while the overall nature of the low-temperature phase diagram remains unchanged, the characteristic field scales associated with the metamagnetic transitions evolve continuously under pressure.
Both the reduction of the maximum magnetization and the increase of the critical fields of MMTs under pressure may indicate the strengthening of AFM exchange interactions.

To visualize the evolution of the magnetic states, we have constructed $B$-$T$ phase diagrams based on isobaric $M(T)$ data at several pressures [Figs.~S5(a)-(c) in the SI]. 
These diagrams confirm that pressure extends the stability region of AFM and SAFM phases.
The diagrams show three different magnetic phases: (i) the PM phase above $T_\mathrm{N1}$, (ii) the $A$-type AFM magnetic state below $T_\mathrm{N1}$, (iii) the SAFM phase below $T_\mathrm{N2}$ in weak magnetic fields. 
With increasing magnetic field, both $T_\mathrm{N1}$ and $T_\mathrm{N2}$ are progressively suppressed at all studied pressures. 
However, at ambient pressure, AFM order collapses at relatively low fields ($T_\mathrm{N1}$ up to $\approx 0.5$~T and $T_\mathrm{N2}$ up to $\approx0.4$~T), whereas under $0.7$~GPa, the transitions survive up to $\sim\!0.9$~T and $0.6$~T, respectively.

As the MMTs were observed only within the SAFM phase ($T<2.7$~K) and for $\textbf{B}\parallel c$, we constructed $B-P$ phase diagram at $1.8$~K based on the $M(B)$ data [see Fig.~S5(d) in the SI]. 
This phase diagram shows that hydrostatic pressure extends the stability regions of AFM, SAFM1 and SAFM2 phases by shifting their critical fields to higher values.

\begin{figure*}[!ht]
	\centering
	\includegraphics[width=\linewidth]{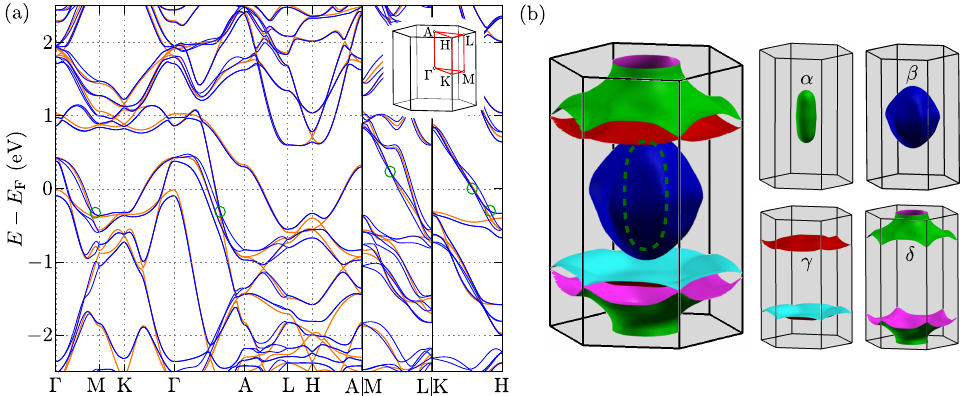}
	\caption{
    (a) The electronic band structure of HoPtSn with $P\bar{6}2m$ symmetry along high symmetry directions of the Brillouin zone (inset). Orange and blue lines represent the results of calculations without and with spin-orbit coupling, respectively.
    (b) The Fermi surface in the absence of the spin--orbit coupling is built from four pockets ($\alpha-\delta$).
    }
	\label{fig.el_band}
\end{figure*}

A similar sensitivity of successive magnetic phases to pressure has been reported in several frustrated magnets. In particular, recent studies on NiBr$_2$ revealed that the collinear and helimagnetic phases exhibit markedly different pressure responses, highlighting the sensitivity of competing magnetic states to lattice compression ~\cite{Qureshi2026}. Similar behavior has also been reported in TbNiAl and UPd$_2$Si$_2$, where pressure modifies the relative stability of different antiferromagnetic states ~\cite{tbnial1,Szlawska}. In HoPtSn, the different pressure responses of $T_{\mathrm{N1}}$ and $T_{\mathrm{N2}}$, together with the pressure-induced increase of the metamagnetic critical fields, indicate that relatively small changes introduced by lattice compression are sufficient to redistribute the stability of the competing low-temperature phases.

These results show that hydrostatic pressure acts primarily as a tuning parameter that reshapes the phase boundaries and redistributes the stability of the existing magnetic states rather than creating qualitatively new phases. The persistence of the first-order transition together with the systematic evolution of the critical fields points to a delicate balance between the competing low-temperature phases in HoPtSn.

\subsection{Electronic band structure calculations}

The metallic character revealed by the calculated electronic structure [Fig.~\ref{fig.el_band}(a)] supports the dominant role of RKKY interactions, where localized Ho magnetic moments are coupled indirectly through conduction electrons. Such long-range interactions are particularly sensitive to the details of the electronic states near the Fermi level and can naturally give rise to competing exchange interactions and multiple magnetic ground states. Because the Ho $4f$ states are highly localized and lie away from the Fermi level, treating them as core states does not qualitatively alter the metallic nature of HoPtSn [see Sec.~S4 in the SI]. 
In the absence of spin--orbit coupling (SOC), the Fermi surface [Fig.~\ref{fig.el_band}(b)] is composed of four pockets. Two with strong three dimensional character ($\alpha$ and $\beta$), and two with quasi-two-dimensional feature ($\gamma$ and $\delta$). The introduction of SOC leads to a weak splitting of bands.

Fig.~\ref{fig.el_band}(a) compares the electronic band structure calculated without (orange lines) and with (blue lines) SOC. 
The inclusion of SOC leads to noticeable band splittings along several high-symmetry directions. 
Nevertheless, due to the symmetry of the system, along some high symmetry directions like e.g. $\Gamma$--M and A--L, the double degeneracy of the bands is not lifted and nodal lines exist.
Interestingly, several Dirac-like crossings are found in close proximity to the Fermi level (highlighted by the green circles).

The strong correspondence observed experimentally between the metamagnetic transitions and the transport anomalies indicates that the electronic states near the Fermi level are highly sensitive to the underlying magnetic reconstruction. In particular, the pronounced magnetoresistance anomalies and the emergence of additional features in the Hall response below $T_{\mathrm N2}$ point to a close interplay between the electronic structure and the competing magnetic phases.
Indeed, the introduction of magnetic order by treating the Ho $4f$ states as valence states, clearly show some sophisticated modifications of the electronic band structure (see Fig.~S6 in the SI).

While the present calculations do not provide a direct microscopic description of the different magnetic states, they offer a framework for understanding the strong coupling between magnetism and transport in HoPtSn. A more detailed understanding of the evolution of the electronic structure across the various magnetic phases will require calculations incorporating the experimentally determined magnetic structures and their evolution under pressure, which is beyond the scope of this work.

\section{Conclusions}
In summary, we investigated the magnetic, thermodynamic, transport, and pressure-dependent magnetization properties of the distorted kagome antiferromagnet HoPtSn. The system exhibits successive antiferromagnetic transitions and a series of field-induced magnetic phases accompanied by pronounced hysteresis, pointing to a delicate balance between competing low-temperature states.

Magnetotransport measurements reveal clear signatures of the magnetic reconstruction, including pronounced anomalies in the magnetoresistance, field-history dependence, and additional features in the Hall response below $T_{\mathrm N2}$. These results demonstrate a strong coupling between the electronic transport and the underlying magnetic phase evolution.

Hydrostatic pressure does not introduce new phases, but continuously modifies the phase boundaries and shifts the metamagnetic critical fields to higher values, indicating that the competing low-temperature phases respond differently to lattice compression. Electronic structure calculations further reveal several Dirac-like crossings near the Fermi level, suggesting that the complex magnetic phase diagram develops on top of an unconventional electronic structure.

These results establish HoPtSn as a distorted kagome antiferromagnet in which competing magnetic phases leave clear fingerprints in the transport properties and whose relative stability can be continuously tuned by hydrostatic pressure.


\section*{Acknowledgment}

Some figures in this work were rendered using {\sc Vesta}~\cite{momma}.
Authors thank Dorota Kowalska and Damian Szymański for performing single crystal X-ray diffractography and EDS analysis, respectively. 
This work was supported by Narodowe Centrum Nauki (National Science Centre, Poland) under Project No. 2021/40/Q/ST5/00066. 


\section*{Supporting information}

Supplementary Information contains additional material characterization and thermodynamic data. Crystal structure, Laue X-ray diffraction results, energy dispersive X-ray spectrum, photo of single crystal. Magnetic susceptibility and inverse magnetic susceptibility as a function of temperature. Magnetization as a function of magnetic field. Temperature dependence of heat capacity at different magnetic fields. Electronic band structure in the presence of different magnetic orders.
 

\section*{Author contributions}
D.K. conceived the study and supervised the project; A.A. and S.C. synthesized the single crystals, conducted the experiments, and analysed the data; A.A. and S.C. performed the pressure-dependent magnetization measurements with the assistance of P.W.; A.P. carried out the {\it ab initio} calculations; A.A., S.C., A.P. and O.P. wrote the manuscript with inputs from all authors. All authors discussed the results and edited the manuscript.

\medskip


\newpage

\pagenumbering{arabic}
\setcounter{page}{1}
\renewcommand{\thepage}{S\arabic{page}}

\setcounter{equation}{0}
\renewcommand{\theequation}{S\arabic{equation}}
\setcounter{figure}{0}
\renewcommand{\thefigure}{S\arabic{figure}}
\setcounter{section}{0}
\renewcommand{\thesection}{S\arabic{section}}
\setcounter{table}{0}
\renewcommand{\thetable}{S\arabic{table}}
\setcounter{page}{1}

\begin{center}
	{\large Supplementary Information for}\\[.2cm]
	\textbf{\large Tunable magnetotransport across competing magnetic phases \\[.2cm] in the distorted kagome antiferromagnet HoPtSn}\\[.2cm]
	Abhinav Agarwal$^{1}$, Snehashish Chatterjee$^{1}$, Andrzej Ptok$^{2}$, \\[.1cm]
	Orest Pavlosiuk$^{1}$, Piotr Wi\'{s}niewski$^{1}$, and Dariusz Kaczorowski$^{1}$\\[.2cm]
{\it$^1$~Institute of Low Temperature and Structure Research, Polish Academy of Sciences, ul.~Ok{\'{o}}lna~2, 50-422 Wroc{\l}aw, Poland\\
$^2$~Institute of Nuclear Physics, Polish Academy of Sciences, W. E. Radzikowskiego 152, PL-31342 Krak\'{o}w, Poland}\\
\end{center}

\begin{figure}[h!]
	\centering
	\includegraphics[width=0.8\linewidth]{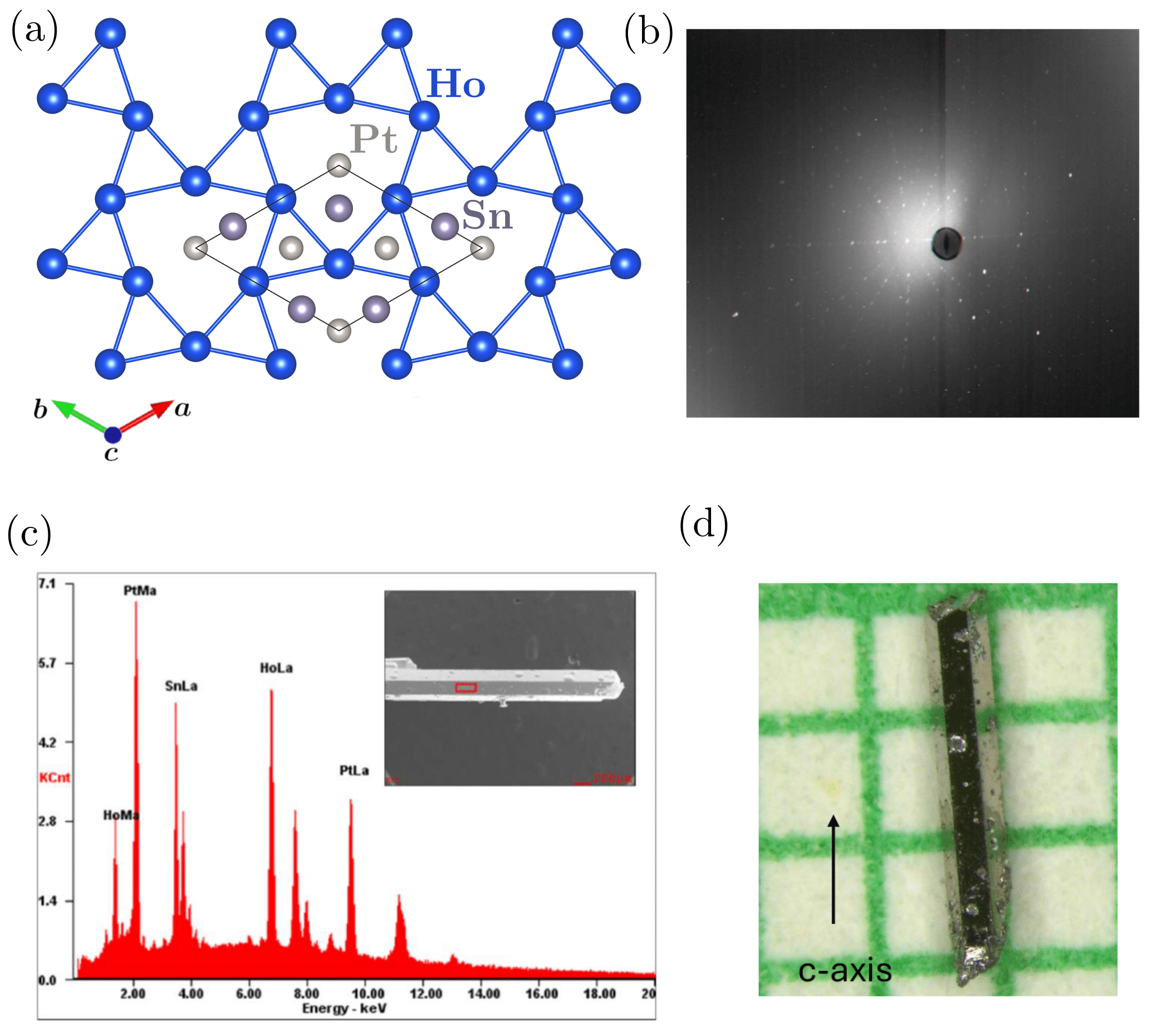}
	\caption{(a) Projection of crystal structure of HoPtSn on the $ab$ plane. (b) Laue diffraction pattern of HoPtSn single crystal. (c) Energy dispersive X-ray (EDS) spectrum and scanning electron microscope image (inset) of HoPtSn single crystal. The chemical composition determined from EDS analysis is $34.27$:$33.44$:$32.30$, close to the nominal $1$:$1$:$1$ ratio. (d) Photograph of HoPtSn single crystal on a $1\!\times\!1$~mm scale. Crystal was grown along $c$ axis.}
	\label{fig:edx}
\end{figure}

\textbf{Contents}:
\begin{itemize}
	\item Sec.~\ref{sec.crystal} -- Material characterization.
	\begin{itemize}
		\item Fig.~\ref{fig:edx} -- Crystal structure, Laue X-ray diffraction results, energy dispersive X-ray spectrum, photo of single crystal.
	\end{itemize}
	\item Sec.~\ref{sec.mag} -- Magnetic properties.
	\begin{itemize}
		\item Fig.~\ref{fig:mh} -- Magnetic susceptibility and inverse magnetic susceptibility as a function of temperature. Magnetization as a function of magnetic field.
	\end{itemize}
	\item Sec.~\ref{sec.hc} -- Heat capacity measurements.
	\begin{itemize}
		\item Fig.~\ref{fig:heatcap} -- Temperature dependence of heat capacity at different magnetic fields. 
	\end{itemize}
	\item Sec.~\ref{sec.el_withf} -- Electronic band structure
	\begin{itemize}
		\item Fig.~\ref{fig.band_mag} -- Electronic band structure in the presence of different magnetic orders.
	\end{itemize}
\end{itemize}

\newpage

\section{Material Characterization}
\label{sec.crystal}

After optimization, we obtain theoretical lattice parameters $a=b=7.500$~\AA\ and $c=4.012$~\AA, which are close to the experimentally reported value.
Ho and Sn atoms occupy Wyckoff positions $3g$ ($0.5947$,~$0$,~$0.5$) and $3f$ ($0.2591$,~$0$,~$0$), respectively, while Pt atoms are located at non-equivalent positions $2c$ ($1/3$,~$2/3$,~$0$) and $1b$ ($0$,~$0$,~$1/2$).
Fig.~S1(a) shows that Ho sublattice forms a distorted kagome lattice.

\vspace{1cm}

\newpage
\section{Magnetic properties}
\label{sec.mag}

\begin{figure}[h!]
	\centering
	\includegraphics[width=\linewidth]{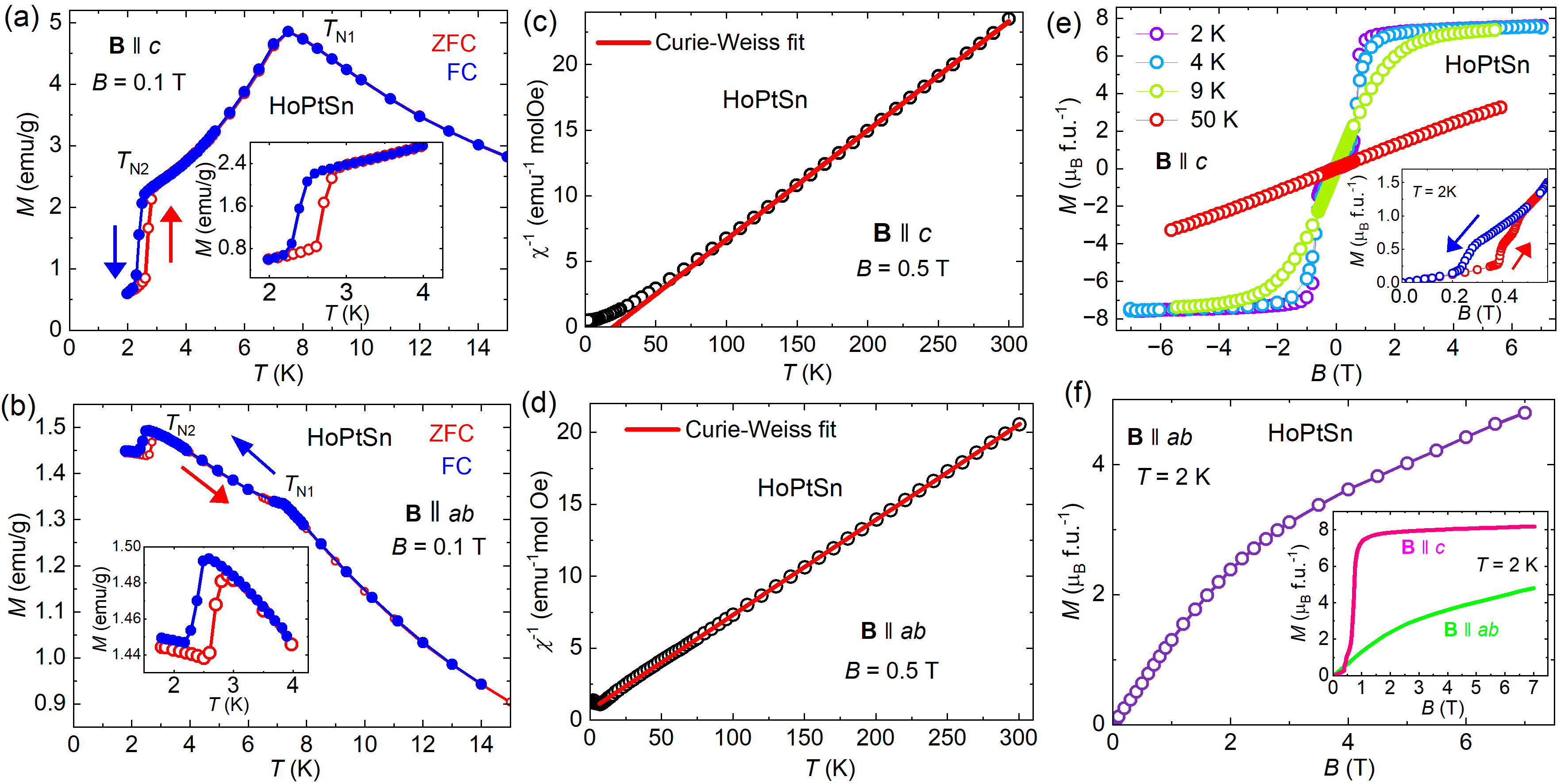}
	\caption{Temperature variation of magnetization $M(T)$ measured under ZFC and FC protocols in $B=0.1$~T for $\textbf{B}\parallel c$ axis (a) and $\textbf{B} \parallel ab$ plane. Insets in (a) and (b) show the hysteresis between ZFC and FC curves near $T_\mathrm{N2}$. Inverse magnetic susceptibility $\chi^{-1}$ measured in $B=0.5$~T for $\textbf{B}\parallel c$ (c) and $\textbf{B}\parallel ab$ (d); red lines show Curie-Weiss fits. (e) Isothermal magnetization $M(B)$ measured at selected temperatures for $\textbf{B}\parallel c$. Inset displays low-field hysteresis observed at $T=2$~K. (f) $M(B)$ measured for $\textbf{B}\parallel ab$ at $T=2$~K. Inset shows $M(B)$ curves measured for both configurations, $\textbf{B}\parallel c$ and $\textbf{B}\parallel ab$.}
	\label{fig:mh}
\end{figure}

The temperature-dependent magnetization, $M(T)$, of HoPtSn single crystals was measured in a magnetic field, $B$, of $0.1$~T applied along the $c$ axis ($\textbf{B}\parallel c$) and within the $ab$ plane ($\textbf{B}\parallel ab$) between $2$ and $15$~K, using both zero-field-cooled (ZFC) and field-cooled (FC) protocols [see Figs.~\ref{fig:mh}(a) and ~\ref{fig:mh}(b)]. 
The $M(T)$ data reveals two successive magnetic phase transitions. 
A pronounced anomaly at $7.3$~K ($T_\mathrm{N1}$) indicates a second-order antiferromagnetic (AFM) transition, while a sharp drop at $2.7$~K ($T_\mathrm{N2}$) signals additional magnetic transition. 
The second transition is accompanied by thermal hysteresis in the range $2$--$3$~K [insets of Figs.~\ref{fig:mh}(c) and ~\ref{fig:mh}(d)] hinting towards its first-order character. 
The abrupt decrease in $M$ below $T_\mathrm{N1}$ for $\textbf{B}\parallel c$, in contrast to the increase for $\textbf{B}\parallel ab$, indicates that the $c$ axis is the easy magnetization axis. 
In general, our $M(T)$ results are consistent with the recent work by Liu {\it et al.}~\cite{hoptsnprm}.

\begin{figure}[h!]
	\centering
	\includegraphics[width=0.8\linewidth]{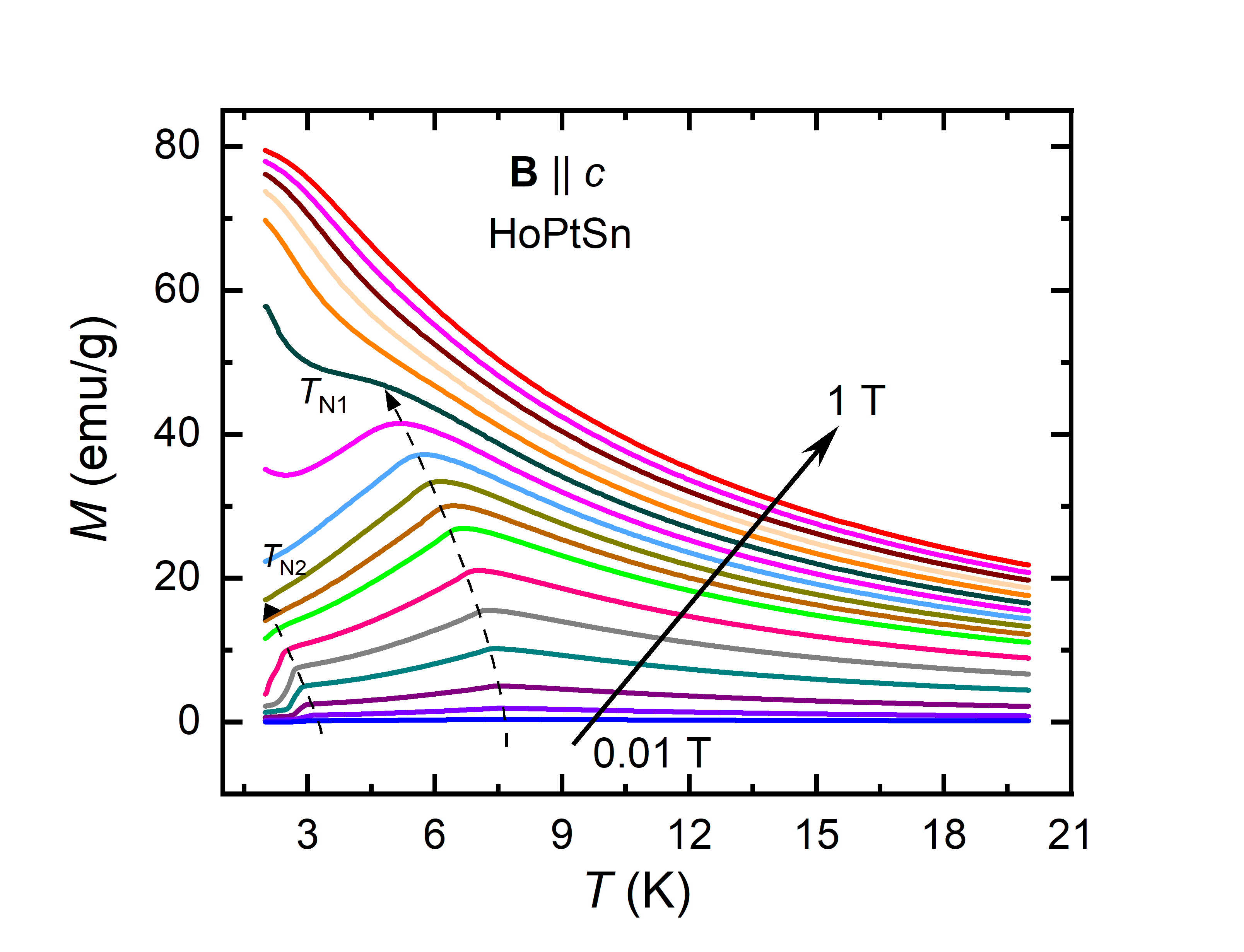}
	\caption{Temperature variation of magnetization $M(T)$ measured for $\textbf{B}\parallel c$ axis from $\textbf{B}$ = 0.01 T to 1 T.}
	\label{fig:mt2}
\end{figure}

The temperature dependence of inverse magnetic susceptibility, $\chi^{-1}(T)$, measured for $\textbf{B}\parallel c$ and $\textbf{B}\parallel ab$ configurations [Fig.~\ref{fig:mh}(c) and Fig.~\ref{fig:mh}(d)]. 
The red lines represent the Curie-Weiss fits, and the results of fitting are described in the main text. 

Fig.~\ref{fig:mh}(e) shows isothermal $M(B)$ curves for $\textbf{B}\parallel c$ recorded at several temperatures. 
At $T=50$~K, $M(B)$ is linear, confirming the paramagnetic (PM) state. 
For $T\leq T_{N1}$, field-induced metamagnetic transitions (MMTs) appear below $1$~T, followed by saturation above $1$~T, with saturation magnetization ($M_S$) close to $8$~$\mu_{B}$/f.u. 
A low-field hysteresis between $0.2$~T and $0.5$~T [see inset to Fig.~Fig.~\ref{fig:mh}(e)] at $2$~K is consistent with a first-order magnetic transition. 
In contrast, $M(B)$ for $\textbf{B}\parallel ab$ [see Fig.~Fig.~\ref{fig:mh}(f)] shows neither magnetic hysteresis nor saturation, confirming strong magnetic anisotropy with the $c$ axis as the easy axis.

\newpage

\section{Heat capacity measurements}
\label{sec.hc}

\begin{figure}[h!]
	\centering
	\includegraphics[width=\linewidth]{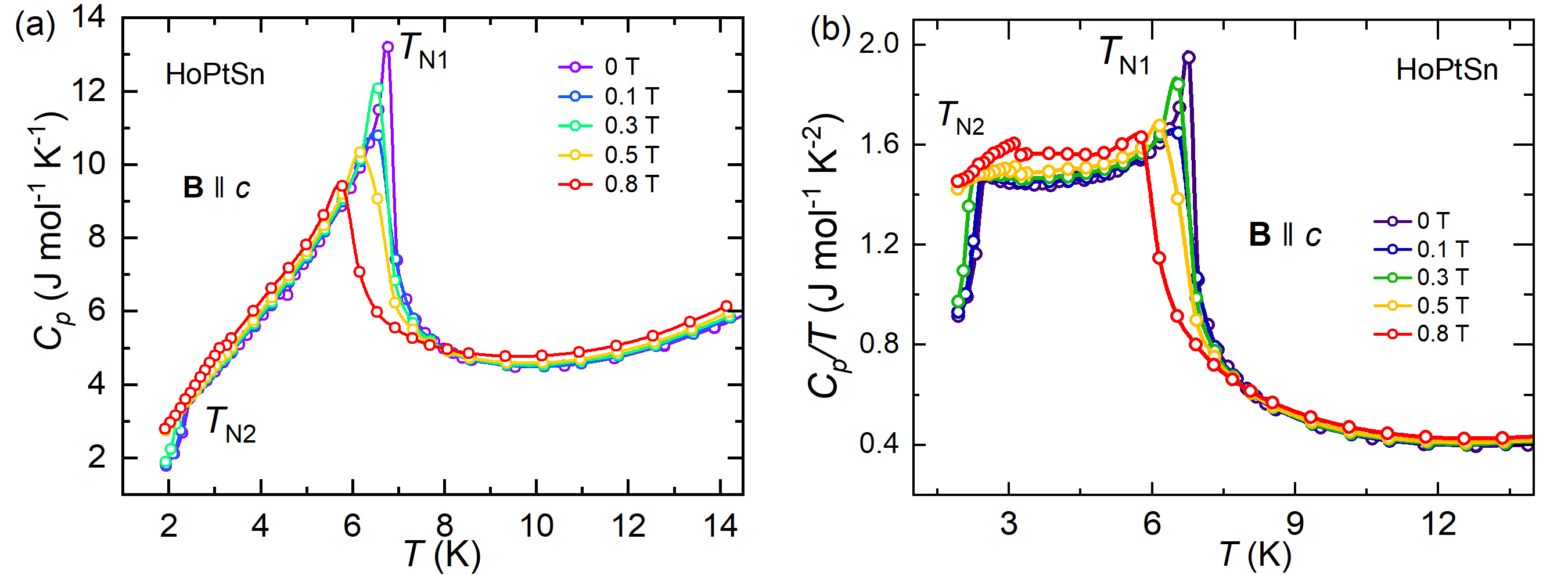}
	\caption{Temperature dependence of heat capacity $C_p$ (a) and heat capacity over temperature $C_p/T$ (b) measured in zero magnetic field and in several magnetic fields applied parallel to $c$ axis.}
	\label{fig:heatcap}
\end{figure}

The heat capacity $C_P(T)$ measured in zero field and with $\textbf{B}\parallel c$ is shown in Fig.~\ref{fig:heatcap}(a). 
A lambda-shaped anomaly appears near $T_\mathrm{N1}$, indicative of a second-order transition, while a sharp drop occurs near $T_\mathrm{N2}$, consistent with a first-order transition; both features are more pronounced in the $C_P/T$ plot [Fig.~\ref{fig:heatcap}(b)].
With increasing magnetic field, both transitions shift to lower temperatures.

\begin{figure}[h!]
	\centering
	\includegraphics[width=\linewidth]{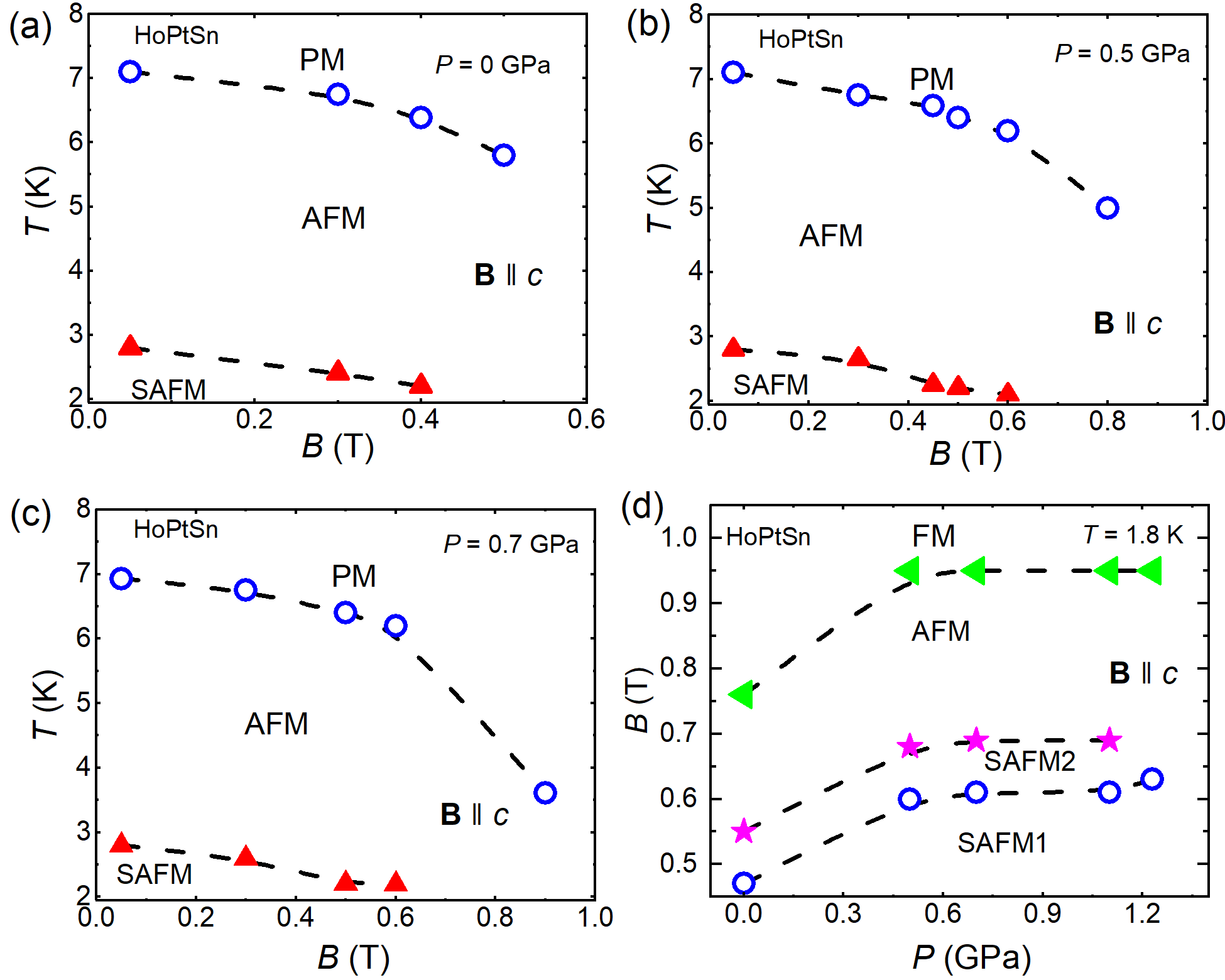}
	\caption{Magnetic field-temperature magnetic phase diagrams of HoPtSn for $0$~GPa (a), $0.5$~GPa (b) and $0.7$~GPa (c). (d) Magnetic field-pressure magnetic phase diagram of HoPtSn at $T=1.8$~K. Dashed lines mark the phase boundaries.}
	\label{phase}
\end{figure}

\newpage

\section{Electronic band structure}
\label{sec.el_withf}

\begin{figure}[!h]
	\centering
	\includegraphics[width=\linewidth]{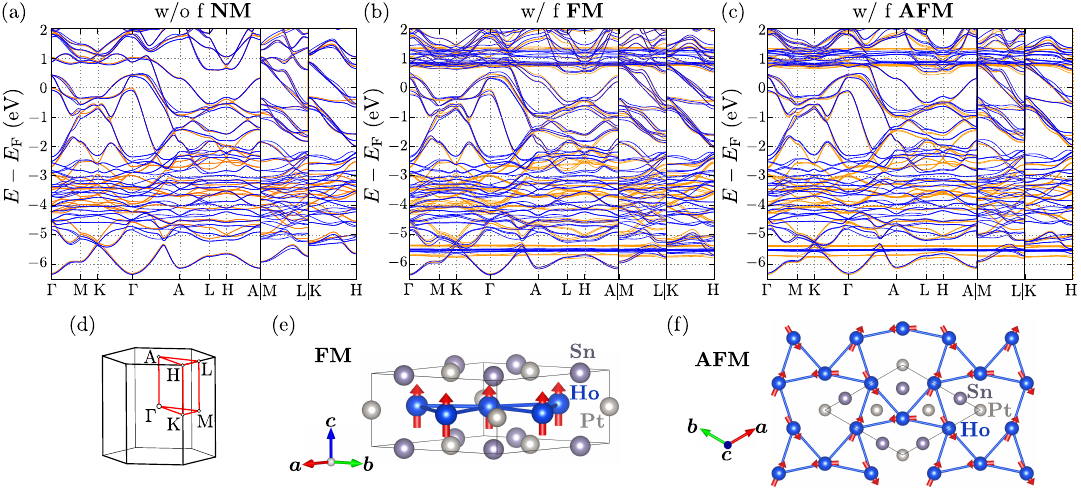}
	\caption{
		The electronic band structures in the presence of magnetic orders.
		(a) Results obtained for Ho $4f$ states treated as core states, corresponding to the non-magnetic (NM) state.
		(b,c) Results obtained for Ho $4f$ states treated as valence states.
		Panels (b) and (c) correspond to the ferromagnetic (FM) and antiferromagnetic (AFM) orders, respectively. 
		Orange and blue lines represent the results obtained in the absence and presence of the spin-orbit coupling, respectively.
		(d) The corresponding Brillouin zone with high-symmetry points.
		Here, the FM order is assumed with the magnetic moments aligned parallel to the $c$ direction (e), while the AFM order is assumed with magnetic moments lying within $ab$ plane (f).
	}
	\label{fig.band_mag}
\end{figure}

The electronic band structure in the presence of different magnetic orders can be obtained within DFT+U calculations for Ho $4f$ states treated as valence states. 
In the simplest cases, for the primitive unit cell, we can recognize the ferromagnetic (FM) order [see Fig.~\ref{fig.band_mag}(e)] and antiferromagnetic (AFM) order [see Fig.~\ref{fig.band_mag}(f)].
Here, we assume the FM order with magnetic moments along $c$ direction -- in such case, the magnetic order does not destroy rotational symmetry.
Contrary to this, due to the magnetic frustration the simplest AFM order can be realized by {\it all-in-all-out}-like order, with magnetic moments within $ab$ plane.
More complicated AFM orders result in Brillouin zone folding, leading to a more complex electonic band structure.

For obtained results, we can simply recognize the bands with strong Ho $4f$ states as mostly dispersionless bands below the Fermi level (around $-5.5$~eV for $U = 6$~eV) -- cf. Fig.~\ref{fig.band_mag}(a) without $f$ states and Fig.~\ref{fig.band_mag}(b,c) with $f$ states.
Regardless of the magnetic order, the main features of the electronic band structures remains similar and are well described by the results obtained without $f$ state [i.e.~Fig.~\ref{fig.band_mag}(a)].

\vspace{3cm}

%
\end{document}